\def\preprint{1}

\ifdefined\preprint
    \documentclass[twoside,onecolumn,12pt]{article}
\else
    \documentclass[twoside,twocolumn,9pt]{article}
\fi

\usepackage{extsizes}
\usepackage[super,sort&compress,comma]{natbib} 
\usepackage[version=3]{mhchem}
\usepackage[left=1.5cm, right=1.5cm, top=1.785cm, bottom=2.0cm]{geometry}
\usepackage{balance}
\usepackage{mathptmx}
\usepackage{sectsty}
\usepackage{graphicx} 
\usepackage{lastpage}
\usepackage[format=plain,justification=justified,singlelinecheck=false,font={stretch=1.125,small,sf},labelfont=bf,labelsep=space]{caption}
\usepackage{float}
\usepackage{fancyhdr}
\usepackage{fnpos}
\usepackage[english]{babel}
\addto{\captionsenglish}{%
  
}
\usepackage{array}
\usepackage{droidsans}
\usepackage{charter}
\usepackage[T1]{fontenc}
\usepackage[usenames,dvipsnames]{xcolor}
\usepackage{setspace}
\usepackage[compact]{titlesec}
\usepackage{hyperref}

\usepackage{bm}
\usepackage{siunitx}

\definecolor{cream}{RGB}{222,217,201}

\begin{document}

\pagestyle{fancy}
\thispagestyle{plain}
\fancypagestyle{plain}{
\renewcommand{\headrulewidth}{0pt}
}

\makeFNbottom
\makeatletter
\renewcommand\LARGE{\@setfontsize\LARGE{15pt}{17}}
\renewcommand\Large{\@setfontsize\Large{12pt}{14}}
\renewcommand\large{\@setfontsize\large{10pt}{12}}
\renewcommand\footnotesize{\@setfontsize\footnotesize{7pt}{10}}
\makeatother

\renewcommand{\thefootnote}{\fnsymbol{footnote}}
\renewcommand\footnoterule{\vspace*{1pt}%
\color{cream}\hrule width 3.5in height 0.4pt \color{black}\vspace*{5pt}} 
\setcounter{secnumdepth}{5}

\makeatletter 
\renewcommand\@biblabel[1]{#1}
\renewcommand\@makefntext[1]%
{\noindent\makebox[0pt][r]{\@thefnmark\,}#1}
\makeatother 
\renewcommand{\figurename}{\small{Fig.}~}
\sectionfont{\sffamily\Large}
\subsectionfont{\normalsize}
\subsubsectionfont{\bf}
\setstretch{1.125} 
\setlength{\skip\footins}{0.8cm}
\setlength{\footnotesep}{0.25cm}
\setlength{\jot}{10pt}
\titlespacing*{\section}{0pt}{4pt}{4pt}
\titlespacing*{\subsection}{0pt}{15pt}{1pt}

\fancyfoot{}
\fancyfoot[LO,RE]{\vspace{-7.1pt}\includegraphics[height=9pt]{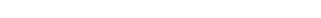}}
\fancyfoot[CO]{\vspace{-7.1pt}\hspace{11.9cm}\includegraphics{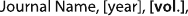}}
\fancyfoot[CE]{\vspace{-7.2pt}\hspace{-13.2cm}\includegraphics{head_foot/RF}}
\fancyfoot[RO]{\footnotesize{\sffamily{1--\pageref{LastPage} ~\textbar  \hspace{2pt}\thepage}}}
\fancyfoot[LE]{\footnotesize{\sffamily{\thepage~\textbar\hspace{4.65cm} 1--\pageref{LastPage}}}}
\fancyhead{}
\renewcommand{\headrulewidth}{0pt} 
\renewcommand{\footrulewidth}{0pt}
\setlength{\arrayrulewidth}{1pt}
\setlength{\columnsep}{6.5mm}
\setlength\bibsep{1pt}

\makeatletter 
\newlength{\figrulesep} 
\setlength{\figrulesep}{0.5\textfloatsep} 

\newcommand{\topfigrule}{\vspace*{-1pt}%
\noindent{\color{cream}\rule[-\figrulesep]{\columnwidth}{1.5pt}} }

\newcommand{\botfigrule}{\vspace*{-2pt}%
\noindent{\color{cream}\rule[\figrulesep]{\columnwidth}{1.5pt}} }

\newcommand{\dblfigrule}{\vspace*{-1pt}%
\noindent{\color{cream}\rule[-\figrulesep]{\textwidth}{1.5pt}} }

\makeatother

\ifdefined\preprint
\else
\twocolumn[
\fi
  \begin{@twocolumnfalse}
\vspace{1em}
\sffamily
\begin{tabular}{m{4.5cm} p{13.5cm} }

 & \noindent\LARGE{\textbf{%
Excitation-energy-dependent photoelectron asymmetry in dissociative ionization of NO induced by phase-locked $\omega + 2\omega$ intense laser fields
}} \\
\vspace{0.3cm} & \vspace{0.3cm} \\

 & \noindent\large{Akane Kurosu,\textit{$^{ab}$} Tomoyuki Endo,$^{\ast}$\textit{$^{b}$} Nobuhisa Ishii,\textit{$^{b}$} Shinichi Fukahori,\textit{$^{c}$} Masakazu Yamazaki,\textit{$^{ac}$} Yasuhiro Ohshima,\textit{$^{a}$} and Ryuji Itakura\textit{$^{b}$}} \\

& \noindent\normalsize{
Photoelectron-photoion coincidence momentum imaging has been performed to investigate electronic excitation processes leading to molecular dissociation of NO$^+$ in phase-locked $\omega + 2\omega$ laser fields.
The observed photoelectron momentum distributions in the NO$^+$ channel show clear asymmetry along the laser polarization direction with a 2$\pi$-periodic oscillation as a function of the phase difference $\Delta \varphi$ between the $\omega$ and $2\omega$ laser fields.
A transition in the dominant contribution from forward-scattered electrons to backward-scattered electrons appears around an electron kinetic energy of $2U_\text{p}$ ($U_\text{p}$: ponderomotive energy) in the NO$^+$ channel, whereas no clear transition is observed in the N$^+$ and O$^+$ channels which require high excitation energies more than 10 eV.
The photoelectron asymmetries in the N$^+$ and O$^+$ channels exhibit different dependencies on the phase difference $\Delta\varphi$ and the electron kinetic energy.
This channel-dependent behavior is attributed to the excitation energies required to populate the respective dissociative states.
Classical trajectory Monte Carlo (CTMC) simulations including electron energy loss due to inelastic scattering qualitatively reproduce the observed photoelectron asymmetries.
These results indicate that electron recollisional excitation plays an important role in molecular dissociation, even for dissociation channels requiring excitation energies higher than $2U_\text{p}$.
} \\

\end{tabular}

 \end{@twocolumnfalse} \vspace{0.6cm}

\ifdefined\preprint
    \doublespacing
\else
  ]
\fi

\renewcommand*\rmdefault{bch}\normalfont\upshape
\rmfamily
\section*{}
\vspace{-1cm}


\footnotetext{\textit{$^{a}$~Department of Chemistry, School of Science, Institute of Science Tokyo, 2-12-1-W4-9 Ookayama, Meguro-ku, Tokyo 152-8550, Japan. \\
$^{b}$~Kansai Institute for Photon Science, National Institutes for Quantum Science and Technology, 8-1-7 Umemidai, Kizugawa, Kyoto 619-0215, Japan.\\
E-mail: endo.tomoyuki@qst.go.jp \\
$^{c}$~Department of Chemistry, Faculty of Science and Technology, Keio University, 3-14-1 Hiyoshi, Kohoku-ku, Yokohama 223-8522, Japan.}}




\section{Introduction}
In molecular dynamics induced by an intense laser field, tunneling ionization and recollision of a liberated electron with an ion core cause various interesting phenomena, such as high-order harmonic generation through recombination~\cite{Itatani2004, S.Baker_science2006, Worner2010}, electron diffraction through elastic scattering~\cite{M.Meckel_Science2008, Blaga2012, Pullen2015}, and electronic excitation~\cite{Niikura2003, M.F.Kling_Science2006, Li_2014, Endo.PRL.2016, Alnaser2014} and non-sequential double ionization~\cite{Hishikawa2007, Bergues2012} through inelastic scattering.

In inelastic scattering, a certain amount of energy is transferred from a colliding photoelectron to a target molecular ion, resulting in electronic excitation, dissociation, and double ionization.
Recollisional electronic excitation has been considered as one of the major mechanisms for dissociation of molecular ions.
So far, quantitative discussions in terms of excitation energy by recollision have been made mainly by measurement of kinetic energy release in fragmentation~\cite{Lein_2007, Xie2012}.
In photoelectron measurement, it is difficult for inelastically scattered electrons to be separated from non-scattered and elastically scattered electrons.
Even if we consider fragment ions produced through electronically excited states, there are possible excitation mechanisms other than recollisional excitation; (I) photoexcitation following photoelectron emission from the highest occupied molecular orbital (HOMO) and (II) photoelectron emission from an inner valence orbital.

For recolliding electrons, backward scattering causes much larger final photoelectron energy than forward scattering because efficient acceleration takes place just after recollision.
If backward and forward scattering processes can be separately identified, it is very useful for us to understand the contribution of recollisional excitation.
Recently, it was demonstrated that the photoelectron momentum distribution of OCS depends on whether an electron is scattered forward or backward using a phase-locked two-color laser field synthesized by $\omega$ and $2\omega$ laser pulses~\cite{Endo_PCCP_2026}.
An electric field of the phase-locked two-color ($\omega + 2\omega$) laser field is expressed as
\begin{eqnarray}
    F(t, \Delta\varphi) & = & F_\omega(t) \cos(\omega t + \varphi_\text{CEP}) \nonumber \\
    & & + F_{2\omega}(t) \cos(2\omega t + 2\varphi_\text{CEP} + \Delta \varphi), \label{eq:laser_elec_field}
\end{eqnarray}
where $F_\omega(t)$ and $F_{2\omega}(t)$ are the envelope functions of laser fields with the carrier frequencies of $\omega$ and $2\omega$, respectively, $\varphi_\text{CEP}$ is the carrier-envelope-phase of the $\omega$ pulse, and $\Delta \varphi$ is the phase difference between the $\omega$ and $2\omega$ pulses.
Since the $\omega + 2\omega$ laser field breaks the spatial inversion symmetry~\cite{Oda_HSakai_2010, Ohmura.PRL.2006, Ohmura_2025}, photoelectron ejection exhibits oriented angular distributions depending on the photoelectron kinetic energy $E_\text{ele}$ and the phase difference $\Delta\varphi$.
As $E_\text{ele}$ increases, the transition from forward to backward scattering processes was clearly observed for OCS in photoelectron momentum distribution as a function of $\Delta\varphi$~\cite{Endo_PCCP_2026}.
The parent ion OCS$^+$ channel and the fragment ion S$^+$ channel exhibit transitions from forward to backward scattering at different $E_\text{ele}$, which is attributed to the electronic excitation energy of OCS$^+$.

In this study, dissociative ionization of nitric oxide (NO) in phase-locked $\omega + 2\omega$ laser fields is investigated using the photoelectron-photoion coincidence (PEPICO) three-dimensional momentum imaging technique.
In the case of NO, there are two fragmentation channels to form $\text{N}^+ + \text{O} + \text{e}^-$ and $\text{N} + \text{O}^+ + \text{e}^-$, in addition to the non-dissociative ionization channel to form $\text{NO}^+ + \text{e}^-$.
These fragmentation processes occur through electronically excited states closely lying in energy. The excitation energies required for fragmentation in both  channels are more than 10 eV and are larger than the maximum final energy $2U_\text{p}$ of the forward-scattered electron, where $U_\text{p}$ is the ponderomotive energy and 4.3 eV in this study.
This means that most of the energy of the recolliding electron is transferred to the molecular ion because the maximum recollisional energy is $3.17U_\text{p}$~\cite{Corkum_1993}.
In contrast, in the dissociative ionization channel of OCS to form S$^+$, the energy for electronic excitation was found to be approximately 4 eV, which is much smaller than the maximum recollisional energy.
To clarify the relation between electronic excitation energy and photoelectron emission dynamics, the direction of electron ejection and its dependence on the shapes of laser electric fields are investigated and compared with classical trajectory Monte Carlo (CTMC) simulations using an electrostatic potential calculated at the CASSCF level.

\section{Experiment}
\begin{figure}[tb]
    \includegraphics[width=\hsize]{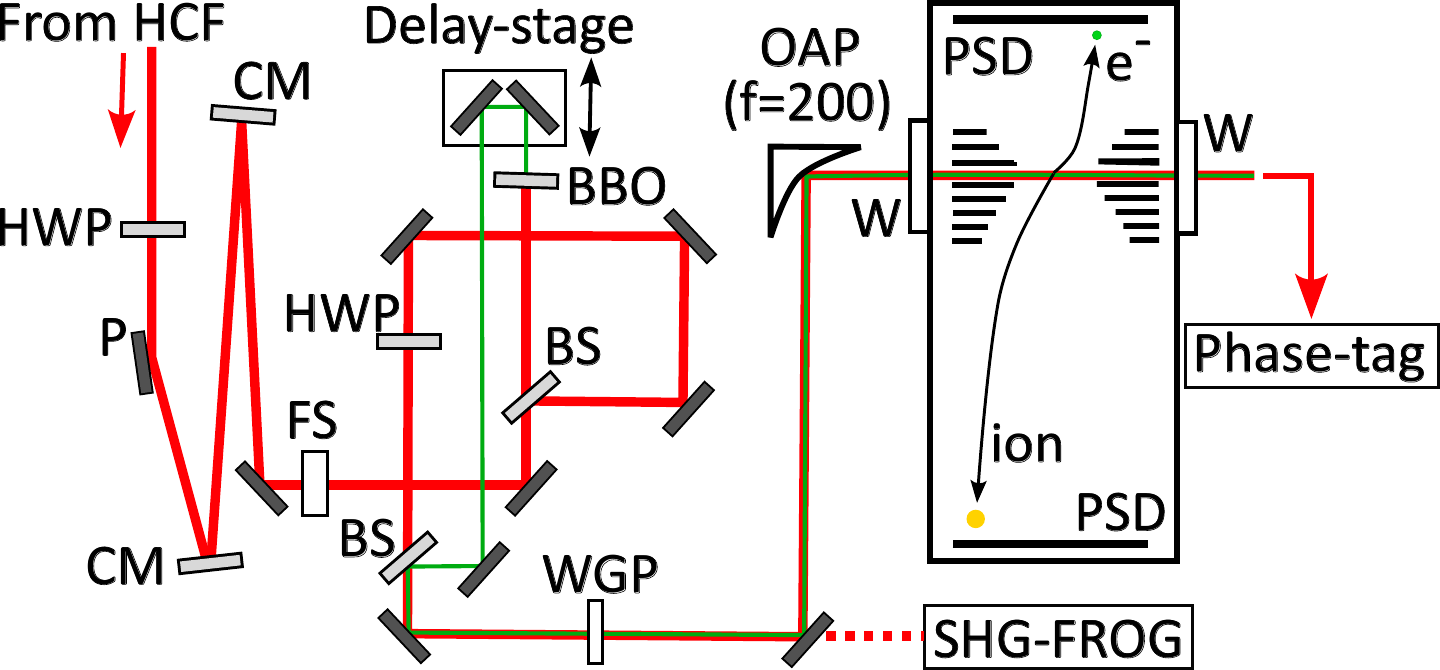} 
    \caption{Schematic of the experimental setup. HCF: hollow-core fiber; HWP: half-waveplate; P: polarizer; CM: chirped mirror; FS: fused silica plate; BS: beam splitter; BBO: $\beta$-barium borate crystal; WGP: wire-grid polarizer; OAP: off-axis parabolic mirror; W: window; SHG-FROG: second harmonic generation frequency-resolved optical gating apparatus; and PSD: position sensitive detector.
    }
    \label{fig:opticalsetup}
\end{figure}

A schematic diagram of the experimental setup is shown in Fig.~\ref{fig:opticalsetup}.
Details of the laser pulse compression system used in this study are described elsewhere~\cite{Ishii_2024}.
Briefly, a fraction of the output pulse energy (1 mJ per pulse) from a commercial Yb:KGW laser (Pharos PH2-SP-10 W-1 mJ-200 kHz, LIGHT CONVERSION; central wavelength: 1033 nm, pulse duration: 184 fs, repetition rate: 10 kHz) is coupled into a Kr-filled (1 atm) hollow-core fiber (HCF) using a concave mirror ($f$ = 1000 mm) to spectrally broaden the pulses.

After the HCF spectral broadening, the pulse energy is controlled by using a half-wave plate and a thin film polarizer.
The pulses are sent through chirped mirrors and a fused silica plate to compensate group-delay dispersion (GDD).
The pulses are then divided into two by a beam splitter ($R:T = 3:7$).
The reflected pulses are used as the fundamental components in phase-locked $\omega + 2\omega$ laser pulses. 
The pulse duration of the $\omega$ pulses is measured to be 28 fs by a second-harmonic generation frequency-resolved optical gating technique~\cite{Trebino.RSI.1997}.
The transmitted pulses are frequency-doubled in a $\beta$-barium borate (BBO, type I) crystal.
The pulse duration of the 2$\omega$ pulses is estimated to be 60 fs based on the GDD of the transmitted materials.
For fine tuning of each pulse energy, the polarizations of the $\omega$ and 2$\omega$ pulses are rotated by half-wave plates for each frequency individually, and then the vertically polarized components of the two-color fields are selected using a wire-grid polarizer and used in the subsequent experiments.
The time delay between the $\omega$ and $2\omega$ pulses is controlled by a delay stage.

The $\omega$ and 2$\omega$ pulses are combined by a harmonic beam splitter ($R$:500-550 nm, $T$:1000-1100 nm) and focused by an off-axis parabolic mirror ($f$ = 200 mm) onto an effusive molecular beam of a gas mixture (He 95\% + NO 5\%) introduced into an ultrahigh vacuum chamber (residual gas pressure $< 10^{-8}$ Pa).
The effective laser field intensity of the fundamental pulse $I_\omega$ at the focal spot is estimated to be $4.4 \times 10^{13}$ W cm$^{-2}$ from the ponderomotive energy shift of $U_\text{p}$ measured in the photoelectron spectra of NO.
The intensity of the second-harmonic pulse $I_{2\omega}$ is estimated to be $3.1\times 10^{12}$ W cm$^{-2}$ from the pulse energy, pulse duration, and input beam diameter.

Details of the PEPICO momentum imaging system used in this study are described elsewhere~\cite{Hosaka2013CorrelationBA, Ikuta_PEPICO, Fukahori_CH3OH_PEPICO}.
Briefly, the generated ions and electrons in the phase-locked $\omega$ + 2$\omega$ laser fields are accelerated in opposite directions by an electrostatic field and detected using respective fast micro-channel plate detectors with position-sensitive delay-line anodes (RoentDek HEX80).
The three-dimensional momentum vector of each charged particle $\mathbf{p} = (p_x, p_y, p_z)$ is obtained by measuring the position on the detector $(x, y)$ and the arrival time $t$ in a single-shot acquisition mode.
The total kinetic energy release (KER) of each fragmentation channel is described as the sum of the kinetic energies of ionic and neutral fragments.
The momentum of the neutral fragment is determined using momentum conservation.
The event rate is kept at about 0.3 per shot to reduce false events.

In this study, a shot-by-shot $\Delta\varphi$ measurement technique is employed using spectral interferometry~\cite{Koke.OL.2008, Feng.OE.2013}.
The residual laser pulse transmitted through the PEPICO apparatus is introduced into another $\beta$-BBO crystal, where a $2\omega$ pulse is generated from the $\omega$ component of the $\omega + 2\omega$ laser pulse.
Then, the interference spectrum of the $2\omega$ pulses generated in the two $\beta$-BBO crystals is measured.
The phase difference $\Delta\varphi$ is determined from the intensities at two selected spectral regions using a home-built phase-tagging system at 10 kHz.
Further details of the phase-tagging system will be reported elsewhere.
The phase difference $\Delta \varphi$ at the focal spot is calibrated by measuring the asymmetry of the N$^+$ fragment ion momentum distribution, which shows its maximum at $\Delta \varphi = 0.1\pi$~\cite{PhysRevA.100.053422}.
The measured photoelectron and photoion momenta are sorted according to the measured $\Delta \varphi$.

\section{Simulations}
The photoelectron momentum distribution in the phase-locked $\omega + 2\omega$ laser fields is simulated using a CTMC method~\cite{Wolter.PRA.2014, Hao.PRA.2020, Endo_PCCP_2026}.
The envelope functions $F_\omega(t)$ and $F_{2\omega}(t)$ in eqn.~(\ref{eq:laser_elec_field}) are assumed to have sin$^2$ envelopes with a full-width of 56 fs.
It should be noted that the following equations are written in atomic units unless otherwise stated.

The position and velocity of the electron as a function of time are calculated by sequentially solving the classical equations of motion;
\begin{eqnarray}
    \frac{d^2z}{dt^2} & = & F(t) -\frac{d}{dz} V(z, r, \beta), \\
    \frac{d^2r}{dt^2} & = & -\frac{d}{dr} V(z, r, \beta),
\end{eqnarray}
where $z$ and $r$ are the parallel and perpendicular components of the cylindrical coordinates with respect to the laser polarization direction, respectively, $\beta$ is the molecular orientation angle with respect to the laser polarization direction, and $V(z, r, \beta)$ is the electrostatic potential of the electronic ground state of NO$^+$.

\begin{figure}
    \includegraphics[width=\hsize]{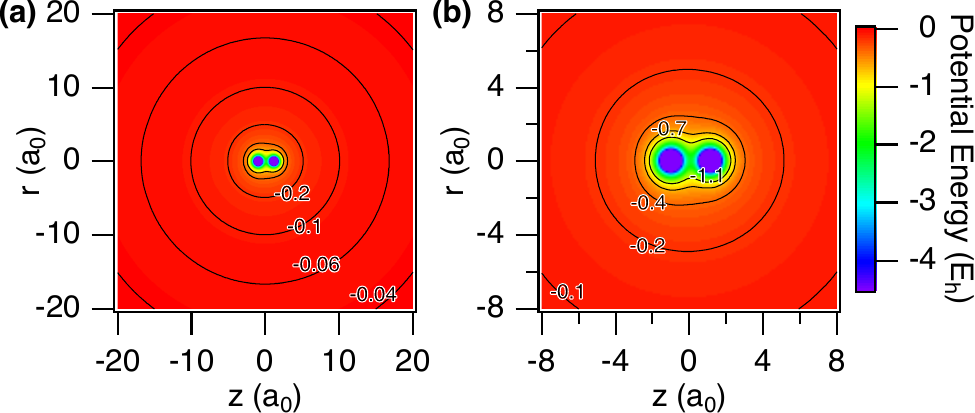}
    \caption{(a) Two-dimensional plots of the electrostatic potential $V(z, r, \beta = 0)$ employed in the CTMC simulation at $\beta = 0$.
    (b) Magnified views of the inner region of (a).
    The position of each nucleus is at the equilibrium position in neutral NO.
    The oxygen and nitrogen atoms are located at $z > 0$ and $z < 0$, respectively.
    The laser polarization direction is along the $z$-axis.}
    \label{fig:CASSCF_PES}
\end{figure}

The electrostatic potential $V(z, r, \beta)$ of NO$^+$ is obtained at the CASSCF(10, 8)/aug-cc-pVTZ level of theory for the inner region (distance from the center of the molecule $R = \sqrt{z^2 + r^2} \leq 16$).
For the outer region ($R \geq 18$), $V(z, r, \beta)$ is obtained as a two-center Coulomb potential;
\begin{equation}
    V(z, r, \beta) = -\sum_i^{i = \text{N, O}} \frac{q_i}{\sqrt{ \left( z - z_i \right)^2 + \left( r - r_i \right)^2 }}, \label{eq:TwoCenter}
\end{equation}
where $q_i$, $z_{i}$, and $r_\text{i}$ are the charge and positions of the atom $i$, respectively.
The bond length is fixed to the equilibrium bond length of neutral NO, $R_\text{e} = 2.15$.
The charges of the N and O atoms are 0.53 and 0.47, respectively, obtained by fitting the CASSCF potential in the outer region.
For the intermediate region $16 < R < 18$, the potential is obtained by cubic spline interpolation between the CASSCF and Coulomb potentials.
The CASSCF-Coulomb combined electrostatic potential is shown in Fig.~\ref{fig:CASSCF_PES}.

The initial electron flux is calculated on the basis of weak-field asymptotic theory (WFAT)~\cite{Tolstikhin.PhysRevA.2011, Madsen.PhysRevA.2012}, which includes the effects of the molecular orbital shape and the permanent dipole moment.
The tunneling ionization rate $\Gamma(\beta, F)$  can be expressed as
\begin{eqnarray}
    \Gamma(\beta, F) & = & \left[ \left| G_{00}(\beta) \right|^2 + \frac{F}{2\kappa^2} \left| G_{01}(\beta) \right|^2 \right] W_{00}(F), \\
    W_{00}(F) & = & \frac{\kappa}{2} \left( \frac{4\kappa^2}{F} \right)^{2/\kappa - 1} \exp \left( -\frac{2\kappa^3}{3F} \right), \label{eq:W00}
\end{eqnarray}
where $G_{00}(\beta)$ and $G_{01}(\beta)$ are the structure factors due to the molecular orbital shape and the dipole moment, and describe the dependence of the ionization rate on the molecular orientation with respect to the laser electric fields.
The field factor is denoted by $W_{00}(F)$, and $\kappa = \sqrt{2I_{\text{p}, \text{NO}}}$ with $I_{\text{p}, \text{NO}}$ being the ionization potential of NO.
The structure factors of NO are taken from ref.~\citenum{Saito.AtDataNuclDataTables.2015}.
To take population depletion into account, the effective tunneling ionization rate $\Gamma_\text{eff}$ at the ionization time $t_i$ is given as
\begin{equation}
    \Gamma_\text{eff}(\beta, F(t_i)) = \left[ 1 - \int_{-\infty}^{t_i} \Gamma_\text{eff}(\beta, F(t)) dt \right] \Gamma(\beta, F(t_i)).
\end{equation}

The tunnel exit position along the laser polarization direction is obtained by numerically solving the equation, $V(z, r = 0, \beta) + zF(t_i) + I_{\text{p}, \text{NO}} = 0$.
The distribution of the initial transverse velocity $v_r(t_i)$ can be expressed~\cite{Pham.PRA.2014} as
\begin{eqnarray}
    P(v_r; t_i) \propto \exp \left[ - \left( \frac{v_r}{\sigma} \right)^2 \right], \label{eq:vr_dist}
\end{eqnarray}
where $\sigma = \sqrt{F(t_i)/\kappa}$.

The other initial conditions are $r(t_i) = 0$ and $v_z(t_i) = 0$.
In this simulation, $t_i$, $\varphi_\text{CEP}$, and $\cos\beta$ are independently sampled from constant distributions over the ranges of $t_i \in [0, 2315.13]$, $\varphi_\text{CEP} \in [-\pi, \pi]$, and $\cos \beta \in [-1, 1]$.
The initial transverse velocity $v_r(t_i)$ is sampled according to the distribution given by eqn.~(\ref{eq:vr_dist}).

Inelastic scattering is taken into account by assuming that the electron loses energy corresponding to excitation energy of NO$^+$ to an electronically excited state, $\Delta E$.
\textcolor{black}{Elastic scattering ($\Delta E = 0$) and inelastic scattering are} assumed to occur when the electron reaches the position at which the field-free potential energy equals the ionization potential of NO$^+$, $I_{\text{p}, \text{NO}^+}$; namely $V(z, r, \beta) = -I_{\text{p}, \text{NO}^+}$.
This corresponds to the classical turning-point boundary for an electron in the HOMO of NO$^+$.
The change in the electron momentum direction at the moment of scattering is not taken into account in the present simulations, which consider only the effect of electron energy loss on the electron trajectories.
It should be noted that such a change in the momentum direction hardly influences the photoelectron asymmetry~\cite{Endo_PCCP_2026}.

\section{Results and Discussion}

Here, we focus on the following three ionization channels;
(i) $\text{NO} \to \text{NO}^+ + \text{e}^-$, 
(ii) $\text{NO} \to \text{NO}^{+*} + \text{e}^- \to \text{N}^+ + \text{O} + \text{e}^-$,
(iii) $\text{NO} \to \text{NO}^{+*} + \text{e}^- \to \text{N} + \text{O}^+ + \text{e}^-$.
The first, second, and third channels are hereafter referred to as the $\text{NO}^+$, $\text{N}^+$, and $\text{O}^+$ channels, respectively. 
Under the present experimental conditions, the $\text{N}^+$ and $\text{O}^+$ yields are less than $0.6\%$ and $0.3\%$ of the $\text{NO}^+$ yield, respectively.
The yield of the doubly charged ion, NO$^{2+}$, is below the detection limit.

\subsection{Measurement of fragment ion momenta}

\begin{figure}[tb]
    \includegraphics[width=\hsize]{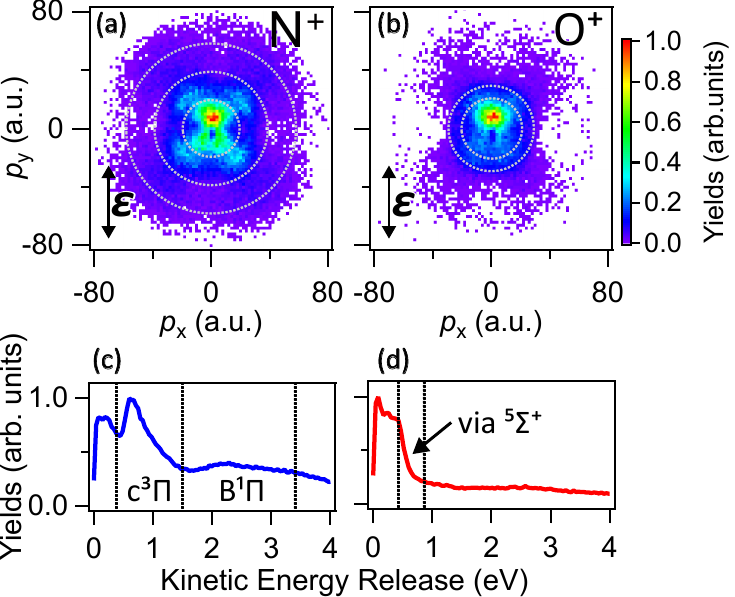}
    \caption{Phase-integrated ion momentum images of the (a) $\text{N}^+$ and (b) $\text{O}^+$ fragment ions generated in phase-locked $\omega + 2\omega$ laser fields ($I_\omega = \SI{4.4e13}{\W\per\cm\squared}$, $I_{2\omega}/I_{\omega} = 0.07$).
    The concentric circles indicate the selected kinetic energy release (KER) regions.
    The laser polarization direction is indicated by $\bm{\varepsilon}$.
    The dip around zero momentum is caused by the lowered sensitivity by the strong signal of NO$^+$. The zero momentum position depends on the ion mass and is determined by the molecular beam velocity and the time-of-flight to the detector.
    KER spectra of the (c) $\text{N}^+$ and (d) $\text{O}^+$ channels.
    The vertical dotted lines delimit the KER ranges used for the photoelectron analysis.
    The energies indicated by these dotted lines correspond to the momenta at the dotted circles in (a) and (b).
    See text for details.
    }
    \label{fig:Ion_momMap_N+_O+}
\end{figure}

The sliced momentum images ($|p_z| \leq 10$ a.u.) of the $\text{N}^+$ and $\text{O}^+$ fragment ions in the phase-locked $\omega + 2\omega$ intense laser fields ($I_\omega = 4.4 \times 10^{13}$ W cm$^{-2}$, $I_{2\omega} = 3.1 \times 10^{12}$ W cm$^{-2}$) are shown in Fig.~\ref{fig:Ion_momMap_N+_O+}(a) and (b), respectively.
The images are obtained by integration over the phase difference $\Delta \varphi$.

\begin{figure}[tb]
    \centering
\ifdefined\preprint
    \includegraphics[height=0.8\vsize]{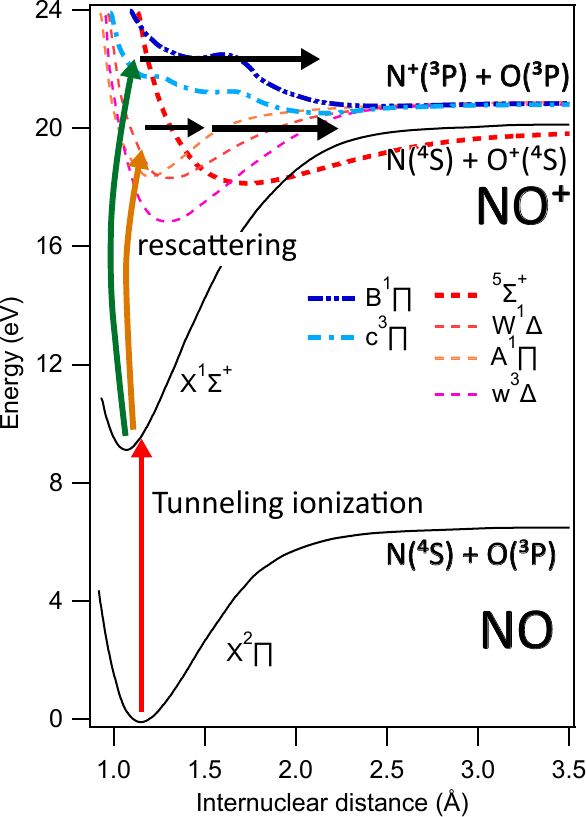}
\else
    \includegraphics[width=\hsize]{Potential_curve_of_NO_ver6.pdf}
\fi
    \caption{Schematic of potential energy curves of NO and $\text{NO}^+$ adopted from ref.~\citenum{PEC_of_NO_1, PEC_of_NO_2, GILMORE1965369} by digitizing the published data.
    Possible dissociation pathways are indicated schematically.
    Electron recollisional excitation following tunneling ionization plays an important role in populating the $c^3\Pi$ and $B^1\Pi$ states in the Franck-Condon region for the N$^+$ channel and the $^5\Sigma^+$ state via the $w^3\Delta$, $W^1\Delta$, and $A^1\Pi$ states for the O$^+$ channel.
    }
    \label{fig:PEC_of_NO}
\end{figure}

Possible dissociation pathways are indicated on the potential energy curves for the relevant electronic states in Fig.~\ref{fig:PEC_of_NO}.
According to molecular ionization theory~\cite{Tong.PRA.2002}, the tunneling ionization rate is highest when the laser polarization direction points toward a lobe of the molecular orbital and lowest when it is aligned along a nodal plane of the molecular orbital.
Since the HOMO of NO in the ground $X^2\Pi$ state is the $2\pi$ orbital, the ionization rate of NO molecules reaches its maximum when the angle between the molecular axis and the laser polarization direction is around 45$^\circ$.
In Fig.~\ref{fig:Ion_momMap_N+_O+}(a) and (b), both N$^+$ and O$^+$ ion momentum images exhibit clear anisotropic angular distributions peaked at approximately 40$^\circ$ with respect to the laser polarization direction.
By a subsequent electron recollision process, NO$^+$ ions are excited from the ground $X^1\Sigma^+$ state to dissociative states such as the $c^3\Pi$ and $B^1\Pi$ states.
Dissociation from these states occurs on a timescale much shorter than molecular rotation; therefore, the fragment ion momentum images reflect the shape of the HOMO.

The KER spectra of the N$^+$ and O$^+$ channels are shown in Fig.~\ref{fig:Ion_momMap_N+_O+}(c) and (d), respectively.
The near-zero KER peaks in both channels, which include contributions from background hydrocarbons, are excluded from the following analysis.
In the high-KER regions, the background signal of CH$_3^+$ (15~u), whose mass lies between those of N$^+$ (14~u) and O$^+$ (16~u), is not negligible.
In the N$^+$ channel, two peaks appear at 0.6 and 2.2 eV, which are assigned to dissociation via the dissociative $c^3\Pi$ (0.38--1.5 eV) and $B^1\Pi$ (1.5--3.4 eV) states, respectively.
Based on the ellipticity dependence of the fragment yields, these two electronically excited states are suggested to be populated by electron recollision following tunneling ionization~\cite{Endo.PRL.2016}.
To exclude the contribution of CH$_3^+$, whose arrival time to the detector partially overlaps with that of the $p_z > 0$ hemisphere in the high KER region of N$^+$, only the $p_z < 0$ hemisphere is used in the subsequent analysis of the N$^+$ channel via the $B^1\Pi$ state.
In the O$^+$ channel, a peak around 0.4 eV is attributed to dissociation through the $^5\Sigma^{+}$ state following recollisional excitation to higher vibrational levels of the $w^3\Delta$, $W^1\Delta$, and $A^1\Pi$ states of NO$^+$~\cite{SAMSON1985443}.
To avoid the contribution of background CH$_3^+$, only the KER range between 0.43 and 0.86 eV is used in the subsequent analysis of the O$^+$ channel.
Previous studies suggested that predissociation of the $w^3\Delta$ and $W^1\Delta$ states occurs through the $^{5}\Sigma^+$ state~\cite{GOVERS1971414}.
Metastable dissociation in the O$^+$ channel is also reported with lifetimes exceeding 100 ns~\cite{Newton.JCP.1969}, which are much longer than the rotational period of NO$^+$~\cite{PEC_of_NO_1}.
Nevertheless, the observed O$^+$ fragments exhibit a clear anisotropic momentum distribution, suggesting rapid dissociation driven by laser-induced coupling between electronic states, such as zero-photon dissociation~\cite{Posthumus.JPB.2000} and bond-softening~\cite{Bucksbaum.PRL.1990}.
Hereafter, the N$^+$ channels via the $c^3\Pi$ and $B^1\Pi$ states and the O$^+$ channel via the $^5\Sigma^+$ state are denoted as the N$^+$($c^3\Pi$), N$^+$($B^1\Pi$), and O$^+$($^5\Sigma^+$) channels, respectively.

\subsection{Measurement of channel-resolved photoelectron momenta}

\begin{figure*}[tb]
    \includegraphics[width=\hsize]{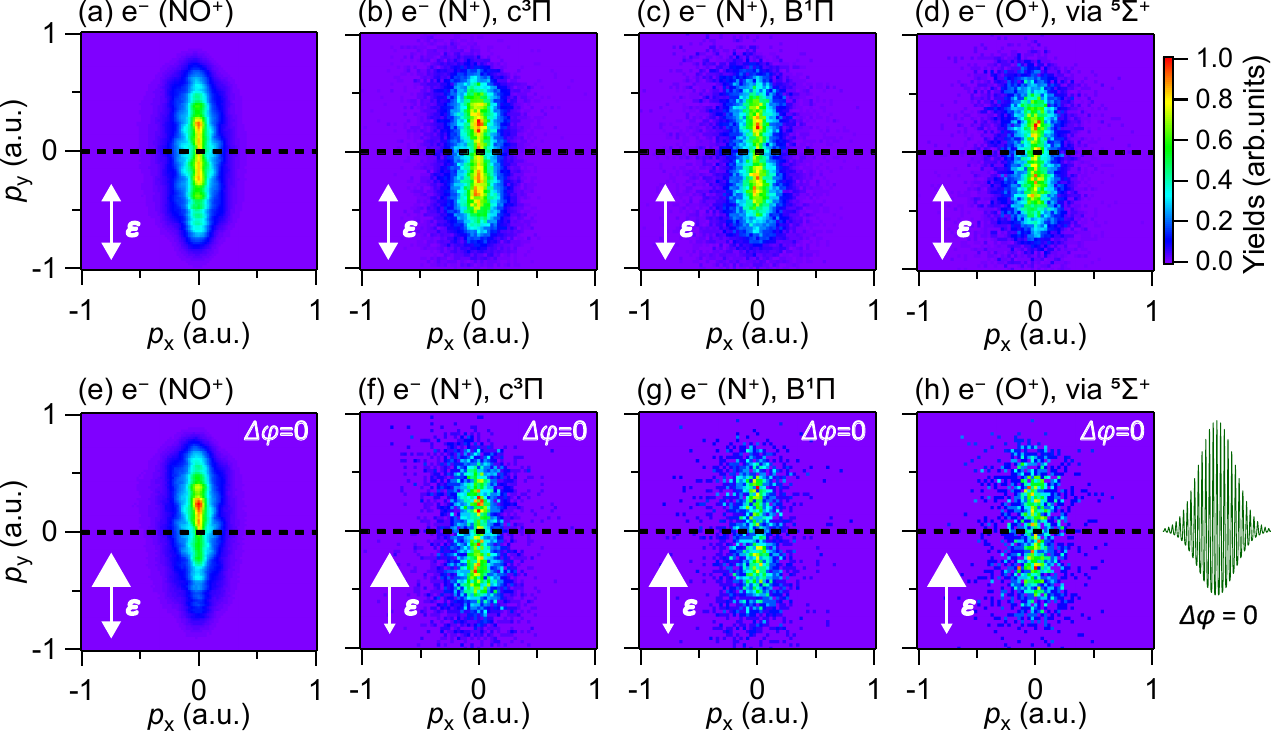}
    \caption{Phase-integrated photoelectron momentum images of (a) the $\text{NO}^+$ channel, (b) the $\text{N}^+$ channel via the $c^3\Pi$ state, (c) the N$^+$ channel via the $B^1\Pi$ state, and (d) the $\text{O}^+$ channel via the $^5\Sigma^+$ state.
    The KER ranges for the fragment channels are indicated in Fig.~\ref{fig:Ion_momMap_N+_O+}.
    (e--h) Same as (a--d), but at $\Delta\varphi = 0$.
    The photoelectron momentum images are shown after applying the $E_\text{ele}$-dependent sensitivity correction described in the text.
    The laser polarization direction is indicated as $\bm{\varepsilon}$.
    The shape of the $\omega + 2\omega$ laser electric field at $\Delta\varphi = 0$ is shown at the bottom-right corner.
    The envelopes of the $\omega$ and 2$\omega$ pulses are assumed to be identical.
    }
    \label{fig:phase-averaged momentum image of photoelectron}
\end{figure*}

The projected photoelectron momentum images of the NO$^+$, N$^+$($c^3\Pi$), N$^+$($B^1\Pi$), and O$^+$($^5\Sigma^+$) channels are shown in Fig.~\ref{fig:phase-averaged momentum image of photoelectron}(a)--(d), respectively.
The images are obtained by integration over the phase difference $\Delta \varphi$.
The selected KER ranges of the N$^+$ and O$^+$ channels are indicated in Fig.~\ref{fig:Ion_momMap_N+_O+}(c) and (d), respectively.
The electron momentum images are anisotropic with respect to the laser polarization direction $\bm{\varepsilon}$ along the $y$-axis.
The electron momentum image of the $\text{NO}^+$ channel shows a periodic peak structure corresponding to above-threshold-ionization peaks, whereas the momentum images of the $\text{N}^+$ and $\text{O}^+$ channels show broad distributions.

Fig.~\ref{fig:phase-averaged momentum image of photoelectron}(e)--(h) are the projected photoelectron momentum images of the NO$^+$, N$^+$($c^3\Pi$), N$^+$($B^1\Pi$), and O$^+$($^5\Sigma^+$) channels at $\Delta\varphi = 0$.
The shape of the laser electric field at $\Delta\varphi = 0$ is shown in the bottom right corner of Fig.~\ref{fig:phase-averaged momentum image of photoelectron}.
The electron momentum image of the $\text{NO}^+$ channel shows an asymmetric distribution with larger electron yields on the larger amplitude side of the laser electric fields ($p_y > 0$).
Meanwhile, the asymmetries in the $\text{N}^+$ and $\text{O}^+$ channels are much less pronounced than that in the $\text{NO}^+$ channel.

The electron momentum distributions show significant differences between the $\text{NO}^+$ and fragment ion channels, suggesting that different electron emission mechanisms dominate these channels.
The following three excitation mechanisms can contribute to the fragment ion channels;
\begin{enumerate}
    \item[(I)] ionization to the ground state followed by multi-photon excitation to dissociative states,
    \item[(II)] tunneling ionization to electronically excited states (photoelectron ejection from an inner valence orbital, e.g., HOMO-1),
    \item[(III)] tunneling ionization to the ground state followed by electron recollisional excitation to dissociative states.
\end{enumerate}

If mechanism (I) is dominant, the photoelectron momentum distributions of the fragment channels are expected to be similar to those of the NO$^+$ channel, since the photoelectrons are not affected by the excitation process after photoelectron ejection.

For mechanism (II), tunneling ionization from the $4\sigma$ (HOMO-3) orbital forms the $c^3\Pi$ and $B^1\Pi$ states, leading to the N$^+$ dissociation, while ionization from the $5\sigma$ (HOMO-1) or $1\pi$ (HOMO-2) orbital can directly form the $A^1\Pi$, $w^3\Delta$, and $W^1\Delta$ states, leading to the O$^+$ dissociation~\cite{PEC_of_NO_1}.
Since the ionization potentials for these states are more than \SI{7}{\eV} higher than that for the ground $X^1\Sigma^+$ state, the field factors $W_{00}$ for ionization from the lower-lying orbitals are expected to be more than seven orders of magnitude smaller than that from the $2\pi$ orbital under the present experimental conditions, according to eqn.~(\ref{eq:W00}).
In addition, the angular distributions of the N$^+$ and O$^+$ fragment ions exhibit butterfly-like patterns (Fig.~\ref{fig:Ion_momMap_N+_O+}(a) and (b)), consistent with the angular dependence of the tunneling ionization rate from the $2\pi$ orbital.
Tunneling ionization from the $5\sigma$, $1\pi$, and $4\sigma$ orbitals is expected to exhibit different angular dependences due to their different orbital symmetries~\cite{Petretti.PRL.2010}.

Based on the above discussions, mechanisms (I) and (II) are less likely to occur.
Mechanism (III) will be discussed in the following sections.

\subsection{Asymmetry in the electron ejection direction}

To quantitatively evaluate the asymmetry in the electron ejection direction, the asymmetry parameter $A$ is defined as 
\begin{equation}
    A(E_{\text{ele}}, \Delta\varphi) = \frac{ Y_{+}(E_{\text{ele}}, \Delta\varphi) - Y_{-}(E_{\text{ele}}, \Delta\varphi) }{ Y_{+}(E_{\text{ele}}, \Delta\varphi) + Y_{-}(E_{\text{ele}}, \Delta\varphi) }, \label{eq:Asymmetry parameter}
\end{equation}
where $Y_+(E_{\text{ele}}, \Delta\varphi)$ and $Y_-(E_{\text{ele}}, \Delta\varphi)$ are the yields of electrons with positive and negative momenta along the $y$-axis, respectively, and $E_\text{ele}$ is the electron kinetic energy.
To compensate for the non-uniform detection efficiency, $Y_{+}(E_{\text{ele}}, \Delta\varphi)$ is multiplied by an energy dependent correction factor.
This correction factor is determined such that the phase-averaged asymmetry parameter becomes zero at each $E_\text{ele}$.

\subsubsection{Photoelectron asymmetry in the $\text{NO}^+$ channel}

\begin{figure*}[tb]
    \includegraphics[width=\hsize]{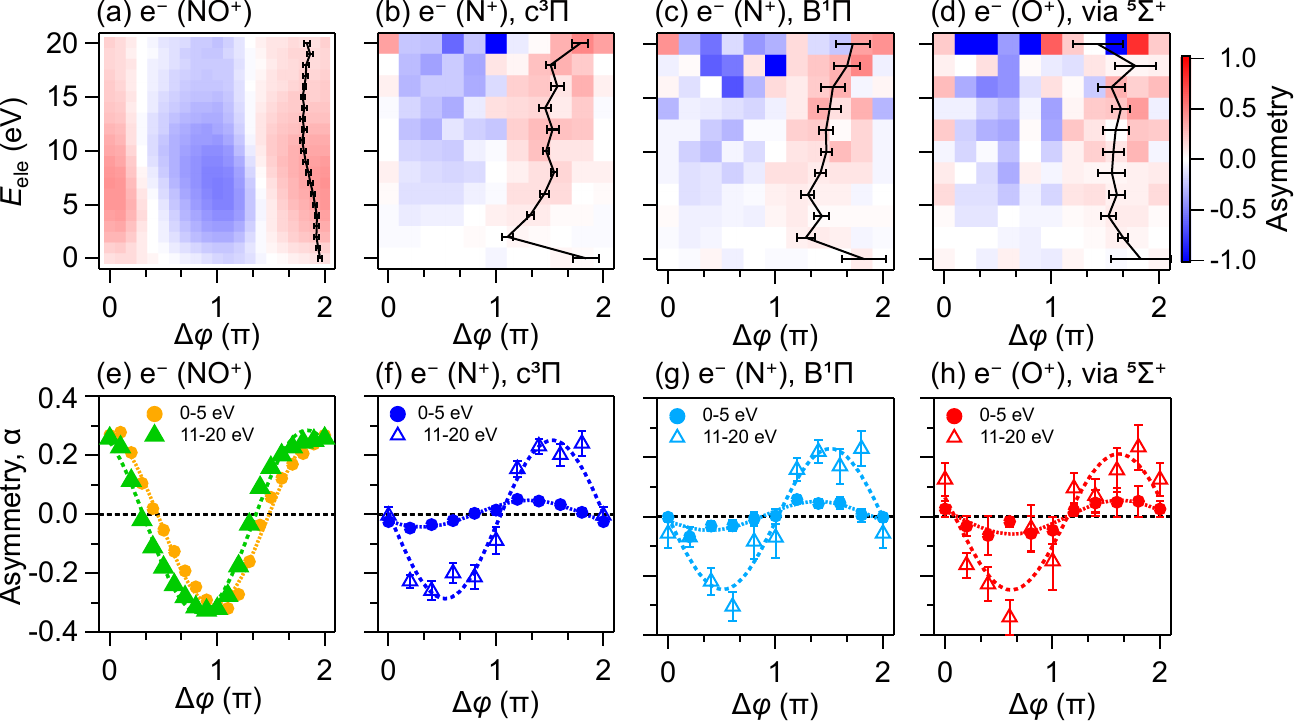}
    \caption{Two-dimensional plots of the asymmetry parameter, $A(E_\text{ele}, \Delta\varphi)$, for (a) the NO$^+$ channel, (b) the $\text{N}^+$ channel via the $c^3\Pi$ state, (c) the N$^+$ channel via the $B^1\Pi$ state, and (d) the $\text{O}^+$ channel via the $^5\Sigma^+$ state.
    The solid lines indicate the phase offset $\eta$ at each $E_\text{ele}$.
    Error bars represent the standard deviation.
    (e-h) The $E_\text{ele}$-integrated asymmetry parameters, $\alpha(\Delta\varphi)$, obtained from $Y_+(E_{\text{ele}}, \Delta\varphi)$ and $Y_-(E_{\text{ele}}, \Delta\varphi)$ integrated over 0-5 eV and 11-20 eV for (a-d), respectively.
    }
    \label{fig:Asym_2D_e_NO}
\end{figure*}

The two-dimensional plot of $A(E_{\text{ele}}, \Delta\varphi)$ of the $\text{NO}^+$ channel is shown in Fig.~\ref{fig:Asym_2D_e_NO}(a).
The asymmetry parameter exhibits a clear $2\pi$-periodic oscillation as a function of $\Delta\varphi$ over the entire energy range, reflecting the modulation of the electron emission direction by the phase-dependent electric field waveform of the $\omega + 2\omega$ laser field.
Close inspection of Fig.~\ref{fig:Asym_2D_e_NO}(a) reveals that the asymmetry parameter also depends on $E_\text{ele}$.
The phase shift of $2\pi$-periodic oscillations in the $E_{\text{ele}}$ range of 5 to 10 eV can be attributed to a change in the dominant process from forward scattering to backward scattering~\cite{Endo_PCCP_2026}.

Under the assumptions that the initial electron momentum at the moment of tunneling ionization is zero and the effects of the Coulomb interaction are negligible, the final momentum of the tunneling electron, $\mathbf{p}_f (t_i)$, is determined by the vector potential at the ionization time $t_i$.
This assumption allows us to estimate the maximum kinetic energy of the photoelectrons depending on $\Delta\varphi$. 
The maximum kinetic energy of forward-scattered electrons varies from $2.1U_\text{p}$ (9.0 eV) to $2.5U_\text{p}$ (10.8 eV) depending on $\Delta\varphi$ under the present experimental conditions ($I_{2\omega}/I_\omega=0.07$).
The observed $E_\text{ele}$ dependence appears around this energy range.

The $E_\text{ele}$-integrated asymmetry parameters $\alpha(\Delta\varphi)$ obtained from $Y_+(E_{\text{ele}}, \Delta\varphi)$ and $Y_-(E_{\text{ele}}, \Delta\varphi)$ integrated over the low-energy (0-5 eV) and high-energy (11-20 eV) regions are shown in Fig.~\ref{fig:Asym_2D_e_NO}(e).
The amplitudes are almost the same in the two energy regions, whereas $\alpha(\Delta\varphi)$ have maximum values at different $\Delta \varphi$.
For a quantitative evaluation, $\alpha(\Delta\varphi)$ for the two energy regions are fitted with a cosine function;
\begin{equation} 
    \alpha(\Delta\varphi) = A_0 \cos(\Delta\varphi - \eta), \label{eq:cosfit} 
\end{equation} 
where $A_0$ is the amplitude and $\eta$ is the phase offset at which the asymmetry parameter reaches its maximum value.
The fitted amplitudes $A_0$ are 0.289(8) and 0.308(9) for the low-energy and high-energy regions, respectively.
The fitted phase offsets $\eta$ are $1.956(9)\pi$ and $1.835(9)\pi$ for the low-energy and high-energy regions, respectively.
The difference in the phase offsets is $\Delta \eta = \eta_\text{high} - \eta_\text{low} = -0.12\pi$.
The fitted phase offsets $\eta$ at each $E_\text{ele}$ are plotted in Fig.~\ref{fig:Asym_2D_e_NO}(a), showing a decreasing trend with increasing $E_\text{ele}$.

The measured difference in the phase offsets between the low- and high-energy regions, $-0.12\pi$, is considerably smaller than the corresponding value of $-0.78\pi$ reported for OCS~\cite{Endo_PCCP_2026}.
This difference may be related to the different ionization potentials of NO (9.26 eV) and OCS (11.18 eV).
Another possible contribution arises from inelastic scattering, including vibrational excitation and electronic excitation to bound states \textcolor{black}{of NO$^+$}, such as the $a^3\Sigma^+$ and $b^3\Pi$ states.
The order-of-magnitude estimate based on the transverse momentum distribution suggests that the returning electron wavepacket has a transverse area of approximately \SI{e-14}{\cm\squared}.
The cross sections for elastic scattering and inelastic scattering involving either vibrational or electronic excitation are calculated to be of the order of \SI{e-15}{\cm\squared} and \SI{e-16}{\cm\squared}, respectively~\cite{Rabadan.JPB.1996, Motapon.PSST.2006}.
Thus, although non-scattered and elastically scattered electrons are expected to dominate the NO$^+$ channel, inelastically scattered electrons may also contribute\textcolor{black}{.}
\textcolor{black}{In contrast, the lowest electronically excited $A^2\Pi$ state of OCS$^+$ can undergo predissociation to S$^+$.
Therefore, the contribution of inelastic scattering to the non-dissociative OCS$^+$ channel may be smaller than to the NO$^+$ channel.}
\textcolor{black}{This may} partly account for the difference in $\Delta\eta$ between NO and OCS.

\subsubsection{Photoelectron asymmetry in the fragment channels}

The two-dimensional plots of $A(E_\text{ele}, \Delta \varphi)$ for the N$^+$($c^3\Pi$), N$^+$($B^1\Pi$), and O$^+$($^5\Sigma^+$) channels are shown in Fig.~\ref{fig:Asym_2D_e_NO}(b)--(d), respectively.
The asymmetry parameters of all channels exhibit clear $2\pi$-periodic oscillations, similar to the NO$^+$ channel.
However, the differences in the asymmetry amplitudes $A_0$ and phase offsets $\eta$ between the NO$^+$ channel and the fragment ion channels further suggest that mechanism (III), tunneling ionization followed by electron recollisional excitation, contributes to the formation of fragment ions.
For mechanism (II), tunneling ionization from an inner valence orbital, since the electron trajectories are primarily governed by the shape of the laser electric field~\cite{Endo_PCCP_2026}, the electron asymmetry of the fragment ion channels is also expected to be similar to that of the NO$^+$ channel.

The $E_\text{ele}$-integrated asymmetry parameters obtained from $Y_+(E_{\text{ele}}, \Delta\varphi)$ and $Y_-(E_{\text{ele}}, \Delta\varphi)$ integrated over the low-energy (0-5 eV) and high-energy (11-20 eV) regions are shown in Fig.~\ref{fig:Asym_2D_e_NO}(f)--(h) for the N$^+$($c^3\Pi$), N$^+$($B^1\Pi$), and O$^+$($^5\Sigma^+$) channels, respectively.
The fitted amplitudes $A_0$ in the high-energy (11-20 eV) region are 0.27(2), 0.24(3), and 0.23(4) for the N$^+$($c^3\Pi$), N$^+$($B^1\Pi$), and O$^+$($^5\Sigma^+$) channels, respectively, and are reduced to 0.045(3), 0.049(7), and 0.057(9) in the low-energy (0-5 eV) region.
For all three fragment channels, the amplitudes in the high-energy region are comparable to that for the NO$^+$ channel, whereas those in the low-energy region are less than one-fifth of that for the NO$^+$ channel.
The significant reduction of the asymmetry amplitudes suggests that the electron trajectories in the low-energy region are strongly modified by scattering in the Coulomb potential.
In the NO$^+$ channel, not only elastically scattered electrons but also non-scattered electrons, which pass farther from the ion core, contribute to the observed photoelectron distributions.
In contrast, inelastically scattered electrons, which pass closer to the ion core, contribute to the fragment ion channels.
Consequently, the electron trajectories in the fragment ion channels are expected to be more strongly affected by the Coulomb interaction.
In addition, the trajectories of these electrons are modified by the loss of kinetic energy and the change in their propagation direction due to inelastic scattering.
These effects are expected to be more influential for lower-energy electrons, whose trajectories are more susceptible to modification by the Coulomb interaction due to their slower velocities.
As a result, the asymmetry amplitudes are reduced in the low-energy region of the fragment ion channels, consistent with the previous study~\cite{Endo_PCCP_2026}.

The fitted phase offsets $\eta$ in the high-energy (11-20 eV) region are $1.53(3)\pi$, $1.51(4)\pi$, and $1.62(6)\pi$ for the N$^+$($c^3\Pi$), N$^+$($B^1\Pi$), and O$^+$($^5\Sigma^+$) channels, respectively, while those in the low-energy (0-5 eV) region are $1.312(2)\pi$, $1.39(5)\pi$, and $1.63(5)\pi$, respectively.
As observed for the asymmetry amplitudes, shifts in $\eta$ from the NO$^+$ channel are more pronounced in the low-energy region than in the high-energy region.
The phase offsets $\eta$ of the fragment ion channels are smaller than those of the NO$^+$ channel, although the values of $\eta$ vary depending on the fragment ion channels.
These results suggest that the observed phase offsets $\eta$ in the fragment ion channels are influenced by inelastic electron scattering.

In addition, the fitted phase offsets $\eta$ indicate different characteristics as a function of $E_\text{ele}$ for the respective channels.
As mentioned above, in the NO$^+$ channel, $\eta$ shifts toward smaller $\Delta \varphi$ with increasing $E_\text{ele}$.
In contrast, in the N$^+$($c^3\Pi$) and N$^+$($B^1\Pi$) channels, $\eta$ shows the opposite trend; $\eta$ shifts toward larger $\Delta \varphi$ with increasing $E_\text{ele}$.
In the O$^+$($^5\Sigma^+$) channel, no clear $E_\text{ele}$ dependence of $\eta$ is observed.
In particular, the asymmetry parameters in the low-energy region below 10 eV for the fragment ion channels differ markedly from those in the NO$^+$ channel.
This suggests that the trajectories of low-energy electrons may be significantly modified.

The excitation energies $\Delta E$ to the $c^3\Pi$ and $B^1\Pi$ states for the N$^+$ channels are \SIlist{12.5; 13.5}{\eV}, respectively, whereas those to the $w^3\Delta$, $W^1\Delta$, and $A^1\Pi$ states for the O$^+$ channels are approximately \SI{10}{\eV}.
The differences in the $E_\text{ele}$ dependence between the fragment ion channels may be related to the excitation energy $\Delta E$, although it is unclear how the trajectories are influenced by $\Delta E$.
To further investigate these effects, we perform the CTMC simulations based on mechanism (III).

\begin{figure*}[tb]
    \centering
    \includegraphics[width=\hsize]{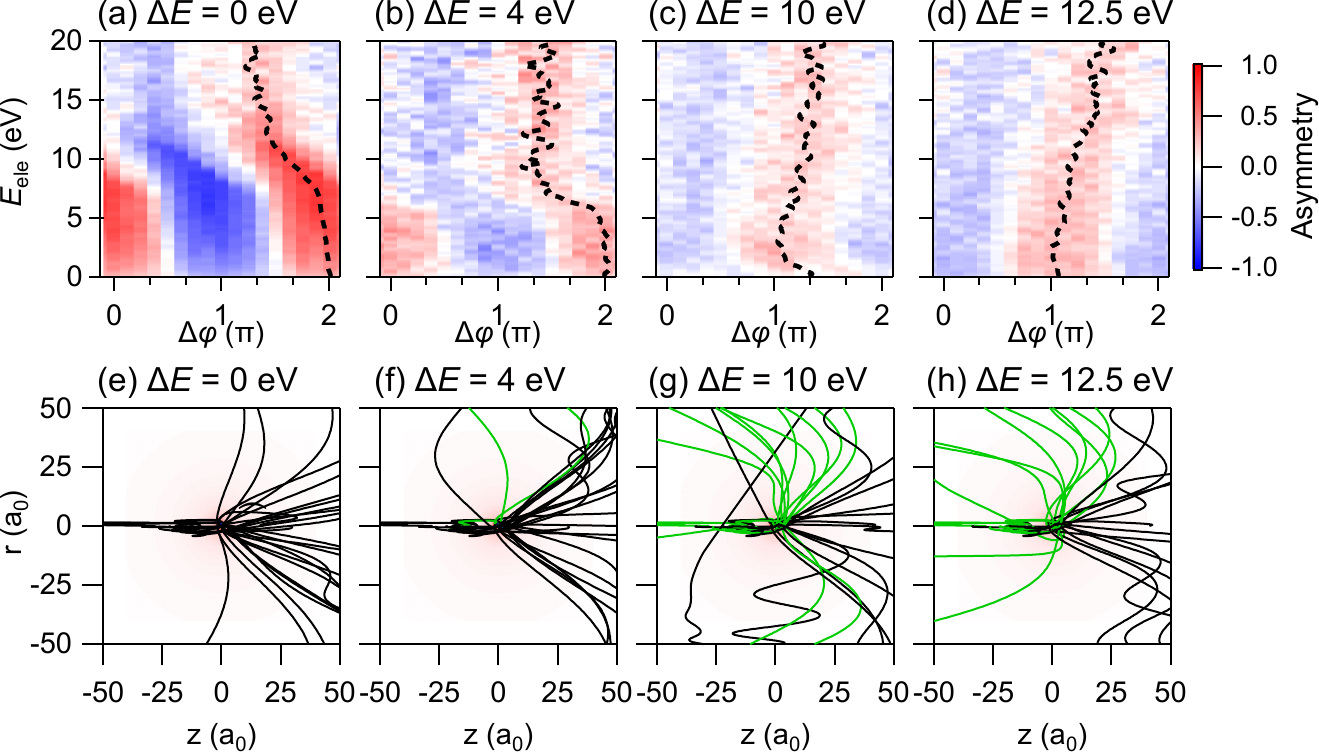}
    \caption{Results of the CTMC simulations.
    (a) Simulated two-dimensional plot of the asymmetry parameter, $A(E_\text{ele}, \Delta\varphi)$, for elastic scattering and non-scattering ($\Delta E = 0$). (b)--(d) Same as (a), but inelastic scattering with excitation energies of $\Delta E = \SIlist{4; 10; 12.5}{\eV}$, respectively.
    The dotted lines indicate the phase offset $\eta$ at each $E_\text{ele}$.
    (e) 25 selected electron trajectories for elastic scattering and non-scattering ($\Delta E = 0$) plotted on the electrostatic potential at molecular orientation of $\beta = \pi/4$.
    See the main text for the details.
    (f)--(h) Same as (e), but for inelastic scattering with excitation energies of $\Delta E = \SIlist{4; 10; 12.5}{\eV}$, respectively.
    The black and green lines represent the electron trajectories with final momenta $p_z > 0$ and $p_z < 0$, respectively.}
    \label{fig:CTMC}
\end{figure*}

\subsection{CTMC simulations}
The CTMC simulation results in the phase-locked $\omega + 2\omega$ laser fields ($I_\omega = 4.5 \times 10^{13}$ W cm$^{-2}$, $I_{2\omega}/I_\omega = 0.07$) are summarized in Fig.~\ref{fig:CTMC}.
The two-dimensional plots of the asymmetry parameters show clear dependencies on the phase difference $\Delta \varphi$ and electron kinetic energy $E_\text{ele}$, as observed in the experiments.
In Fig.~\ref{fig:CTMC}(a), a prominent asymmetry with the amplitude of 0.59 is observed in the low-energy region (0--5 eV) for elastic scattering \textcolor{black}{and non-scattering} ($\Delta E = 0$).
As shown in Fig.~\ref{fig:CTMC}(b)--(d), the asymmetry amplitudes for inelastic scattering in the low-energy regions (0--5 eV) are 0.33, 0.17, and 0.28 for $\Delta E = \SIlist{4; 10; 12.5}{\eV}$, respectively, which are substantially smaller than that for $\Delta E = 0$.
In contrast, in the high-energy regions (15--20 eV), the asymmetry amplitudes are similar, with values of 0.21, 0.23, 0.16, and 0.16 for $\Delta E = \SIlist{0; 4; 10; 12.5}{\eV}$, respectively.
The reduction in the low-energy region is consistent with experimental observations for the fragment ion channels, suggesting that the trajectories of low-energy electrons are strongly modified by inelastic scattering.

For elastic scattering and non-scattering ($\Delta E = 0$), the phase offsets $\eta$ shift towards smaller values with increasing $E_\text{ele}$, consistent with the experimental results.
As observed in the experiment, the onset of $\eta$ shift occurs around $2U_\text{p}$.
The shift can be attributed to a change in the dominant contribution from forward-scattered to backward-scattered electrons.
The simulation predicts a much larger phase shift of $\Delta \eta = -0.6\pi$ between low- and high-energy regions than the observed value of $-0.12\pi$.
This discrepancy may partly arise from limitations of the CASSCF potential used in this study and the neglect of nuclear motion.

Additional CTMC simulations suggest that the magnitude of $\Delta \eta$ decreases with decreasing ionization potential or increasing laser field strength.
A lower ionization potential and a stronger laser electric field lead to a shorter tunnel exit distance from the molecular ion, where electrons with slow velocities are strongly influenced by the Coulomb potential.
These results suggest that differences in the initial conditions of the tunneling electrons and their subsequent trajectories may contribute to the observed difference in $\Delta \eta$ between \textcolor{black}{NO and OCS as discussed in Section~4.3.1}.

For inelastic scattering, the phase offsets $\eta$ show clear dependencies on the excitation energy $\Delta E$.
The excitation energies $\Delta E = \SIlist{10;12.5}{\eV}$ correspond to the O$^+$($^5\Sigma^+$) and N$^+$($c^3\Pi$) channels, respectively.
For $\Delta E = \SI{4}{\eV}$, which is smaller than $2U_\text{p}$, the onset of $\eta$ shift occurs at an electron kinetic energy lower than that for elastic scattering by $\Delta E$.
For $\Delta E = \SI{10}{\eV}$, which is slightly larger than $2U_\text{p}$, the onset becomes unclear, and $\eta$ shows a weak dependence on $E_\text{ele}$, as observed in the O$^+$ channel.
For $\Delta E = \SI{12.5}{\eV}$, which is larger than $2U_\text{p}$, the onset is no longer clearly observed, and $\eta$ shifts toward larger values with increasing $E_\text{ele}$.
This trend is opposite to that for elastic scattering and inelastic scattering with $\Delta E = \SI{4}{\eV}$.
No significant difference is observed between the CTMC results for $\Delta E = \SIlist{12.5;13.5}{\eV}$, consistent with the experimental results in the two N$^+$ channels.
These simulations qualitatively reproduce the observed asymmetry parameters of the respective ion channels by varying the excitation energy $\Delta E$.

Lastly, we discuss the origin of the pronounced changes in the asymmetry parameters in the low-energy region.
Fig.~\ref{fig:CTMC}(e) shows 25 selected trajectories of electrons with initial positions $z(t_i) < 0$ and final momenta $p_z > 0$ for elastic scattering ($\Delta E = 0$) in the phase-locked $\omega + 2\omega$ laser fields at $\Delta \varphi = 0$ and $\beta = \pi/4$.
Fig.~\ref{fig:CTMC}(f)--(h) show the corresponding trajectories with the same initial conditions as those in Fig.~\ref{fig:CTMC}(e), but for inelastic scattering with $\Delta E = \SIlist{4;10;12.5}{\eV}$, respectively.
The black and green trajectories correspond to electrons with final momenta of $p_z > 0$ and $p_z < 0$, respectively.
To quantify this effect, 100 trajectories are examined for each excitation energy $\Delta E$.
The numbers of trajectories with $p_z > 0$ and $p_z < 0$ are 73:27, 50:50, and 39:61 for $\Delta E = \SIlist{4;10;12.5}{\eV}$, respectively.
At $\Delta E = \SI{12.5}{\eV}$, more than half of electrons are emitted in the opposite direction compared with $\Delta E = 0$.
In contrast, for electrons with initial positions $z(t_i) < 0$ and final momenta $p_z < 0$ for elastic scattering ($\Delta E = 0$), the corresponding numbers of trajectories with $p_z > 0$ and $p_z < 0$ are 28:72, 34:66, and 32:68 for $\Delta E = \SIlist{4;10;12.5}{\eV}$, respectively.
Thus, the fraction of electrons whose final emission direction is reversed reaches approximately 30\% at most.
These results indicate that electron energy loss due to inelastic scattering can reverse the final momentum direction along the laser polarization direction.
Electrons with $z(t_i) < 0$ and $p_z > 0$ at $\Delta E = 0$, which are regarded as forward-scattered electrons, are more strongly affected by energy loss.
This is consistent with the reduced asymmetry amplitudes in the low-energy region for the fragment ion channels.

Overall, the CTMC simulations qualitatively reproduce the experimentally observed energy dependence of the photoelectron asymmetry in the fragment ion channels, highlighting the importance of energy loss due to inelastic electron scattering.
Quantitative discrepancies remain between the simulations and experimental results, particularly in the values of the phase offset $\eta$, which may arise from limitations in the CASSCF electrostatic potential, assumptions regarding the initial conditions of electrons, and the neglect of nuclear motion and changes in the electrostatic potential due to electronic excitation.

\section*{Conclusion}
We have investigated electron recollisional excitation leading to molecular dissociation of $\text{NO}^+$ in the phase-locked $\omega + 2\omega$ intense laser fields (28 fs, $I_\omega = \SI{4.4e13}{\W\per\cm\squared}$, $I_{2\omega} = \SI{3.1e12}{\W\per\cm\squared}$), using a photoelectron-photoion coincidence three-dimensional momentum imaging technique.

Three-dimensional momenta of the N$^+$ and O$^+$ fragment ions show clear anisotropic distributions peaked at approximately 40$^\circ$ with respect to the laser polarization direction.
These angular distributions reflect the orientation dependence of the tunneling ionization rate of NO, and suggest that dissociation occurs on a timescale much shorter than molecular rotation.
From the KER spectra, two dissociation pathways via the $c^3\Pi$ and $B^1\Pi$ states are distinguished for the N$^+$ channel, whereas multiple excitation pathways leading to dissociation via the $^5\Sigma^+$ state are considered for the O$^+$ channel.

The photoelectron momentum distributions in the NO$^+$ channel show clear asymmetry depending on the phase difference $\Delta \varphi$ between $\omega$ and $2\omega$ electric fields.
The electron asymmetry also depends on the electron kinetic energy $E_\text{ele}$, and the phase offset $\eta$, at which the asymmetry reaches its maximum value, shifts toward smaller $\Delta \varphi$ as $E_\text{ele}$ increases across $2U_\text{p}$.
This shift is attributed to a change in dominant contributions from forward-scattered electrons to backward-scattered electrons.
In contrast, the photoelectron asymmetry in the N$^+$ channel exhibits a gradual shift of the phase offset $\eta$ toward larger $\Delta\varphi$ with increasing $E_\text{ele}$, and no clear $E_\text{ele}$ dependence is observed in the O$^+$ channel.

These behaviors for the N$^+$ and O$^+$ channels differ from those previously observed for the S$^+$ channel from OCS, in which the energy dependence of $\eta$ shows the $\Delta \varphi$ dependence similar to that in the OCS$^+$ channel with an energy shift of $\Delta E = \SI{4}{\eV}$ toward lower $E_\text{ele}$.
In contrast, the excitation energy for the O$^+$ and N$^+$ channels from NO are $\Delta E = \SIlist{10; 12.5}{\eV}$, exceeding $2U_\text{p} = \SI{8.6}{\eV}$.
The relatively large electron energy loss due to inelastic scattering significantly modifies the electron trajectories, resulting in different asymmetry parameters $A(E_\text{ele}, \Delta\varphi)$ between the NO$^+$ and fragment ion channels.
The CTMC simulations using the CASSCF potential, including electron energy loss due to inelastic scattering, qualitatively reproduce the experimental observations.

These results demonstrate that the phase-dependent photoelectron asymmetry is sensitive to electron energy loss due to inelastic scattering and provides information on the electron recollisional excitation processes leading to molecular dissociation for larger excitation energies than $2U_\text{p}$.

\section*{Author contributions}
A. K.: Formal analysis, Investigation, Visualization, Writing - original draft.
T. E.: Conceptualization, Formal analysis, Investigation, Supervision, Writing - review \& editing.
N. I.: Investigation,  Writing - review \& editing.
S. F.: Writing - review \& editing.
M. Y.: Supervision, Writing - review \& editing.
Y. O.: Supervision, Writing - review \& editing.
R. I.: Supervision, Writing - review \& editing.
All authors approved the final version of the manuscript.

\section*{Conflicts of interest}
There are no conflicts to declare.

\section*{Data availability}
The data supporting the findings of this study are available within the article. Additional raw data are available from the corresponding author upon reasonable request.

\section*{Acknowledgements}
This work was partially supported by JSPS KAKENHI (Grant Numbers JP19K15515, JP22K14654, JP22H02043, JP23K23311, JP25K01725, and JP25K01735), by JST FOREST Program (Grant Number JPMJFR201X, Japan), and JST SPRING (Grant Number JPMJSP2180, Japan).
The authors are grateful to Y. Hagihara for technical support.



\balance


\bibliography{NO_two_color} 

@string{PCCP = "Phys. Chem. Chem. Phys."}

@string{PRA = "Phys. Rev. A"}

@string{PRL = "Phys. Rev. Lett."}

@string{APEX = "Appl. Phys. Express"}

@string{RSI = "Rev. Sci. Instrum."}

@string{JCP = "J. Chem. Phys."}

@string{JQSRT = "J. Quant. Spectrosc. Radiat. Transf."}

@string{CPL = "Chem. Phys. Lett."}

@string{JPB = "J. Phys. B: At. Mol. Opt. Phys."}

@string{OL = "Opt. Lett."}

@PREAMBLE{
 "\providecommand{\noopsort}[1]{}" 
 # "\providecommand{\singleletter}[1]{#1}%" 
}

@article{Ishii_2024,
doi = {10.35848/1882-0786/ad3cb5},
url = {https://doi.org/10.35848/1882-0786/ad3cb5},
year = {2024},
month = {apr},
publisher = {IOP Publishing},
volume = {17},
number = {4},
pages = {042006},
author = {Ishii, Nobuhisa and Itakura, Ryuji},
title = {Sub-two-cycle intense pulse generation based on two-stage hollow-core fiber compression using an ytterbium amplifier},
journal = APEX
}

@article{PhysRevA.100.053422,
  title = {Angle dependence of dissociative tunneling ionization of NO in asymmetric two-color intense laser fields},
  author = {Endo, Tomoyuki and Fujise, Hikaru and Hasegawa, Hiroka and Matsuda, Akitaka and Fushitani, Mizuho and Tolstikhin, Oleg I. and Morishita, Toru and Hishikawa, Akiyoshi},
  journal = PRA,
  volume = {100},
  issue = {5},
  pages = {053422},
  numpages = {8},
  year = {2019},
  month = {Nov},
  publisher = {American Physical Society},
  doi = {10.1103/PhysRevA.100.053422},
  url = {https://link.aps.org/doi/10.1103/PhysRevA.100.053422}
}

@article{Hosaka2013CorrelationBA,
  title={Correlation between a photoelectron and a fragment ion in dissociative ionization of ethanol in intense near-infrared laser fields.},
  author={Kouichi Hosaka and Atsushi Yokoyama and Kaoru Yamanouchi and Ryuji Itakura},
  journal=JCP,
  year={2013},
  volume={138 20},
  pages={
          204301
        },
  url={https://api.semanticscholar.org/CorpusID:33429779}
}

@article{Ikuta_PEPICO, 
year = {2022}, 
title = {{Multichannel dissociative ionization of ethanol in intense ultraviolet laser fields: Energy correlation between photoelectron emission and fragment recoil}}, 
author = {Ikuta, Tomoya and Hosaka, Kouichi and Akagi, Hiroshi and Kannari, Fumihiko and Itakura, Ryuji}, 
journal = PRA, 
issn = {2469-9926}, 
doi = {10.1103/physreva.106.023106}, 
pages = {023106}, 
number = {2}, 
volume = {106}
}

@article{Fukahori_CH3OH_PEPICO,
  title = {Orientation-angle-resolved photoelectron angular distribution in dissociative ionization of methanol induced by an intense ultraviolet laser pulse},
  author = {Fukahori, Shinichi and Otobe, Tomohito and Akagi, Hiroshi and Yamanouchi, Kaoru and Itakura, Ryuji},
  journal = PRA,
  volume = {107},
  issue = {5},
  pages = {053118},
  numpages = {15},
  year = {2023},
  month = {May},
  publisher = {American Physical Society},
  doi = {10.1103/PhysRevA.107.053118},
  url = {https://link.aps.org/doi/10.1103/PhysRevA.107.053118}
}

@article{Endo_PCCP_2026, 
year = {2026}, 
title = {{Electron recollisional excitation of OCS$^+$ in phase-locked $\omega + 2\omega$ intense laser fields}}, 
author = {Endo, Tomoyuki and Otobe, Tomohito and Itakura, Ryuji}, 
journal = PCCP, 
issn = {1463-9076}, 
doi = {10.1039/d5cp04819b}, 
pmid = {41705461}, 
eprint = {2408.14148}, 
pages = {6018--6028}, 
number = {9}, 
volume = {28}
}

@article{Wolter.PRA.2014, 
year = {2014}, 
title = {{Formation of very-low-energy states crossing the ionization threshold of argon atoms in strong mid-infrared fields}}, 
author = {Wolter, Benjamin and Lemell, Christoph and Baudisch, Matthias and Pullen, Michael G. and Tong, Xiao-Min and Hemmer, Michaël and Senftleben, Arne and Schröter, Claus Dieter and Ullrich, Joachim and Moshammer, Robert and Biegert, Jens and Burgdörfer, Joachim}, 
journal = PRA, 
issn = {1050-2947}, 
doi = {10.1103/physreva.90.063424}, 
pages = {063424}, 
number = {6}, 
volume = {90},
}

@article{Hao.PRA.2020, 
year = {2020}, 
title = {{Effect of Coulomb field on laser-induced ultrafast imaging methods}}, 
author = {Hao, XiaoLei and Bai, YuXing and Zhao, XiaoYun and Li, Chan and Zhang, JingYu and Wang, JiLing and Li, WeiDong and Wang, ChuanLiang and Quan, Wei and Liu, XiaoJun and Shu, Zheng and Liu, Mingqing and Chen, Jing}, 
journal = PRA, 
issn = {2469-9926}, 
doi = {10.1103/physreva.101.051401}, 
pages = {051401}, 
number = {5}, 
volume = {101}
}

@article{Tolstikhin.PhysRevA.2011, 
year = {2011}, 
title = {{Theory of tunneling ionization of molecules: Weak-field asymptotics including dipole effects}}, 
author = {Tolstikhin, Oleg I. and Morishita, Toru and Madsen, Lars Bojer}, 
journal = PRA, 
issn = {1050-2947}, 
doi = {10.1103/physreva.84.053423}, 
url = {https://link.aps.org/doi/10.1103/PhysRevA.84.053423}, 
pages = {053423}, 
number = {5}, 
volume = {84}
}

@article{Madsen.PhysRevA.2012, 
year = {2012}, 
title = {{Application of the weak-field asymptotic theory to the analysis of tunneling ionization of linear molecules}}, 
author = {Madsen, Lars Bojer and Tolstikhin, Oleg I. and Morishita, Toru}, 
journal = PRA, 
issn = {1050-2947}, 
doi = {10.1103/physreva.85.053404}, 
url = {https://link.aps.org/doi/10.1103/PhysRevA.85.053404}, 
pages = {053404}, 
number = {5}, 
volume = {85}
}

@article{Saito.AtDataNuclDataTables.2015, 
year = {2015}, 
title = {{Structure factors for tunneling ionization rates of diatomic molecules}}, 
author = {Saito, Ryoichi and Tolstikhin, Oleg I. and Madsen, Lars Bojer and Morishita, Toru}, 
journal = {At. Data Nucl. Data Tables}, 
issn = {10902090}, 
doi = {10.1016/j.adt.2015.02.001}, 
url = {http://dx.doi.org/10.1016/j.adt.2015.02.001}, 
pages = {4--49}, 
volume = {103-104}
}

@article{Pham.PRA.2014, 
year = {2014}, 
title = {{Molecular Siegert states in an electric field. II. Transverse momentum distribution of the ionized electrons}}, 
author = {Pham, Vinh N T and Tolstikhin, Oleg I and Morishita, Toru}, 
journal = PRA, 
doi = {10.1103/physreva.89.033426}, 
url = {http://adsabs.harvard.edu/cgi-bin/nph-data\_query?bibcode=2014PhRvA..89c3426P\&link\_type=EJOURNAL}, 
pages = {033426}, 
number = {3}, 
volume = {89}, 
month = {03}
}

@article{PEC_of_NO_1,
    author = {Albritton, D. L. and Schmeltekopf, A. L. and Zare, R. N.},
    title = {{Potential energy curves for NO$^+$}},
    journal = JCP,
    volume = {71},
    number = {8},
    pages = {3271--3279},
    year = {1979},
    month = {10},
    issn = {0021-9606},
    doi = {10.1063/1.438757},
    url = {https://doi.org/10.1063/1.438757}
}

@article{PEC_of_NO_2,
    author = {Partridge, Harry and Langhoff, Stephen R. and Bauschlicher, Charles W., Jr.},
    title = {{Theoretical study of the spectroscopy of NO$^+$}},
    journal = JCP,
    volume = {93},
    number = {10},
    pages = {7179--7186},
    year = {1990},
    month = {11},
    issn = {0021-9606},
    doi = {10.1063/1.459716},
    url = {https://doi.org/10.1063/1.459716}
}

@article{Trebino.RSI.1997, 
year = {1997}, 
title = {{Measuring ultrashort laser pulses in the time-frequency domain using frequency-resolved optical gating}}, 
author = {Trebino, Rick and DeLong, Kenneth W and Fittinghoff, David N and Sweetser, John N and Krumbügel, Marco A and Richman, Bruce A and Kane, Daniel J}, 
journal = RSI, 
issn = {0034-6748}, 
doi = {10.1063/1.1148286}, 
pages = {3277--3295}, 
number = {9}, 
volume = {68}
}

@article{Endo.PRL.2016,
  year = {2016},
  title = {Imaging Electronic Excitation of {NO} by Ultrafast Laser Tunneling Ionization},
  author = {Endo, Tomoyuki and Matsuda, Akitaka and Fushitani, Mizuho and Yasuike, Tomokazu and Tolstikhin, Oleg I. and Morishita, Toru and Hishikawa, Akiyoshi},
  journal = PRL,
  issn = {0031-9007},
  doi = {10.1103/physrevlett.116.163002},
  pmid = {27152798},
  url = {https://link.aps.org/doi/10.1103/PhysRevLett.116.163002},
  pages = {163002},
  number = {16},
  volume = {116}
}

@article{GILMORE1965369,
title = {Potential energy curves for N2, NO, O2 and corresponding ions},
journal = JQSRT,
volume = {5},
number = {2},
pages = {369--389},
year = {1965},
issn = {0022-4073},
doi = {https://doi.org/10.1016/0022-4073(65)90072-5},
url = {https://www.sciencedirect.com/science/article/pii/0022407365900725},
author = {Forrest R. Gilmore}
}

@article{SAMSON1985443,
title = {Kinetic energies of fragment ions produced by dissociative photoionization of NO},
journal = CPL,
volume = {119},
number = {5},
pages = {443--446},
year = {1985},
issn = {0009-2614},
doi = {https://doi.org/10.1016/0009-2614(85)80452-8},
url = {https://www.sciencedirect.com/science/article/pii/0009261485804528},
author = {James A.R. Samson and G.C. Angel and O.P. Rustgi}
}

@article{GOVERS1971414,
title = {Translational spectroscopy of the unimolecular dissociation NO+ → O+ + N},
journal = CPL,
volume = {12},
number = {2},
pages = {414--418},
year = {1971},
issn = {0009-2614},
doi = {https://doi.org/10.1016/0009-2614(71)85100-X},
url = {https://www.sciencedirect.com/science/article/pii/000926147185100X},
author = {T.R. Govers and J. Schopman}
}

@Article{Itatani2004,
author={Itatani, J.
and Levesque, J.
and Zeidler, D.
and Niikura, Hiromichi
and P{\'e}pin, H.
and Kieffer, J. C.
and Corkum, P. B.
and Villeneuve, D. M.},
title={Tomographic imaging of molecular orbitals},
journal={Nature},
year={2004},
month={Dec},
day={01},
volume={432},
number={7019},
pages={867--871},
issn={1476-4687},
doi={10.1038/nature03183},
url={https://doi.org/10.1038/nature03183}
}

@article{S.Baker_science2006,
author = {S. Baker  and J. S. Robinson  and C. A. Haworth  and H. Teng  and R. A. Smith  and C. C. Chirilă  and M. Lein  and J. W. G. Tisch  and J. P. Marangos },
title = {Probing Proton Dynamics in Molecules on an Attosecond Time Scale},
journal = {Science},
volume = {312},
number = {5772},
pages = {424--427},
year = {2006},
doi = {10.1126/science.1123904},
URL = {https://www.science.org/doi/abs/10.1126/science.1123904},
eprint = {https://www.science.org/doi/pdf/10.1126/science.1123904}}

@Article{Worner2010,
author={W{\"o}rner, H. J.
and Bertrand, J. B.
and Kartashov, D. V.
and Corkum, P. B.
and Villeneuve, D. M.},
title={Following a chemical reaction using high-harmonic interferometry},
journal={Nature},
year={2010},
month={Jul},
day={01},
volume={466},
number={7306},
pages={604--607},
issn={1476-4687},
doi={10.1038/nature09185},
url={https://doi.org/10.1038/nature09185}
}

@article{M.Meckel_Science2008,
author = {M. Meckel  and D. Comtois  and D. Zeidler  and A. Staudte  and D. Pavičić  and H. C. Bandulet  and H. Pépin  and J. C. Kieffer  and R. Dörner  and D. M. Villeneuve  and P. B. Corkum },
title = {Laser-Induced Electron Tunneling and Diffraction},
journal = {Science},
volume = {320},
number = {5882},
pages = {1478--1482},
year = {2008},
doi = {10.1126/science.1157980},
URL = {https://www.science.org/doi/abs/10.1126/science.1157980},
eprint = {https://www.science.org/doi/pdf/10.1126/science.1157980}}

@Article{Blaga2012,
author={Blaga, Cosmin I.
and Xu, Junliang
and DiChiara, Anthony D.
and Sistrunk, Emily
and Zhang, Kaikai
and Agostini, Pierre
and Miller, Terry A.
and DiMauro, Louis F.
and Lin, C. D.},
title={Imaging ultrafast molecular dynamics with laser-induced electron diffraction},
journal={Nature},
year={2012},
month={Mar},
day={01},
volume={483},
number={7388},
pages={194--197},
issn={1476-4687},
doi={10.1038/nature10820},
url={https://doi.org/10.1038/nature10820}
}

@Article{Pullen2015,
author={Pullen, Michael G.
and Wolter, Benjamin
and Le, Anh-Thu
and Baudisch, Matthias
and Hemmer, Micha{\"e}l
and Senftleben, Arne
and Schr{\"o}ter, Claus Dieter
and Ullrich, Joachim
and Moshammer, Robert
and Lin, C. D.
and Biegert, Jens},
title={Imaging an aligned polyatomic molecule with laser-induced electron diffraction},
journal={Nat. Commun.},
year={2015},
month={Jun},
day={24},
volume={6},
number={1},
pages={7262},
issn={2041-1723},
doi={10.1038/ncomms8262},
url={https://doi.org/10.1038/ncomms8262}
}

@Article{Niikura2003,
author={Niikura, Hiromichi
and L{\'e}gar{\'e}, F.
and Hasbani, R.
and Ivanov, Misha Yu
and Villeneuve, D. M.
and Corkum, P. B.},
title={Probing molecular dynamics with attosecond resolution using correlated wave packet pairs},
journal={Nature},
year={2003},
month={Feb},
day={01},
volume={421},
number={6925},
pages={826--829},
issn={1476-4687},
doi={10.1038/nature01430},
url={https://doi.org/10.1038/nature01430}
}

@article{M.F.Kling_Science2006,
author = {M. F. Kling  and Ch. Siedschlag  and A. J. Verhoef  and J. I. Khan  and M. Schultze  and Th. Uphues  and Y. Ni  and M. Uiberacker  and M. Drescher  and F. Krausz  and M. J. J. Vrakking },
title = {Control of Electron Localization in Molecular Dissociation},
journal = {Science},
volume = {312},
number = {5771},
pages = {246--248},
year = {2006},
doi = {10.1126/science.1126259},
URL = {https://www.science.org/doi/abs/10.1126/science.1126259},
eprint = {https://www.science.org/doi/pdf/10.1126/science.1126259}}

@article{Li_2014,
doi = {10.1088/0953-4075/47/12/124020},
url = {https://doi.org/10.1088/0953-4075/47/12/124020},
year = {2014},
month = {jun},
publisher = {IOP Publishing},
volume = {47},
number = {12},
pages = {124020},
author = {Li, H and Alnaser, A S and Tong, X M and Betsch, K J and Kübel, M and Pischke, T and Förg, B and Schötz, J and Süßmann, F and Zherebtsov, S and Bergues, B and Kessel, A and Trushin, S A and Azzeer, A M and Kling, M F},
title = {Intensity dependence of the attosecond control of the dissociative ionization of D2},
journal = JPB
}

@Article{Alnaser2014,
author={Alnaser, A. S.
and K{\"u}bel, M.
and Siemering, R.
and Bergues, B.
and Kling, Nora G.
and Betsch, K. J.
and Deng, Y.
and Schmidt, J.
and Alahmed, Z. A.
and Azzeer, A. M.
and Ullrich, J.
and Ben-Itzhak, I.
and Moshammer, R.
and Kleineberg, U.
and Krausz, F.
and de Vivie-Riedle, R.
and Kling, M. F.},
title={Subfemtosecond steering of hydrocarbon deprotonation through superposition of vibrational modes},
journal={Nat. Commun.},
year={2014},
month={May},
day={08},
volume={5},
number={1},
pages={3800},
issn={2041-1723},
doi={10.1038/ncomms4800},
url={https://doi.org/10.1038/ncomms4800}
}

@article{Hishikawa2007,
  title = {Visualizing Recurrently Migrating Hydrogen in Acetylene Dication by Intense Ultrashort Laser Pulses},
  author = {Hishikawa, Akiyoshi and Matsuda, Akitaka and Fushitani, Mizuho and Takahashi, Eiji J.},
  journal = PRL,
  volume = {99},
  issue = {25},
  pages = {258302},
  numpages = {4},
  year = {2007},
  month = {Dec},
  publisher = {American Physical Society},
  doi = {10.1103/PhysRevLett.99.258302},
  url = {https://link.aps.org/doi/10.1103/PhysRevLett.99.258302}
}

@Article{Bergues2012,
author={Bergues, Boris
and K{\"u}bel, Matthias
and Johnson, Nora G.
and Fischer, Bettina
and Camus, Nicolas
and Betsch, Kelsie J.
and Herrwerth, Oliver
and Senftleben, Arne
and Sayler, A. Max
and Rathje, Tim
and Pfeifer, Thomas
and Ben-Itzhak, Itzik
and Jones, Robert R.
and Paulus, Gerhard G.
and Krausz, Ferenc
and Moshammer, Robert
and Ullrich, Joachim
and Kling, Matthias F.},
title={Attosecond tracing of correlated electron-emission in non-sequential double ionization},
journal={Nat. Commun.},
year={2012},
month={May},
day={08},
volume={3},
number={1},
pages={813},
issn={2041-1723},
doi={10.1038/ncomms1807},
url={https://doi.org/10.1038/ncomms1807}
}

@article{Lein_2007,
doi = {10.1088/0953-4075/40/16/R01},
url = {https://doi.org/10.1088/0953-4075/40/16/R01},
year = {2007},
month = {aug},
publisher = {},
volume = {40},
number = {16},
pages = {R135},
author = {Lein, Manfred},
title = {Molecular imaging using recolliding electrons},
journal = JPB
}

@article{Xie2012,
  title = {Attosecond-Recollision-Controlled Selective Fragmentation of Polyatomic Molecules},
  author = {Xie, Xinhua and Doblhoff-Dier, Katharina and Roither, Stefan and Sch{\"o}ffler, Markus S. and Kartashov, Daniil and Xu, Huailiang and Rathje, Tim and Paulus, Gerhard G. and Baltu{\ifmmode \check{s}\else \v{s}\fi{}}ka, Andrius and Gr{\"a}fe, Stefanie and Kitzler, Markus},
  journal = PRL,
  volume = {109},
  issue = {24},
  pages = {243001},
  numpages = {5},
  year = {2012},
  month = {Dec},
  publisher = {American Physical Society},
  doi = {10.1103/PhysRevLett.109.243001},
  url = {https://link.aps.org/doi/10.1103/PhysRevLett.109.243001}
}

@article{Corkum_1993,
  title = {Plasma perspective on strong field multiphoton ionization},
  author = {Corkum, P. B.},
  journal = PRL,
  volume = {71},
  issue = {13},
  pages = {1994--1997},
  numpages = {0},
  year = {1993},
  month = {Sep},
  publisher = {American Physical Society},
  doi = {10.1103/PhysRevLett.71.1994},
  url = {https://link.aps.org/doi/10.1103/PhysRevLett.71.1994}
}

@article{Petretti.PRL.2010, 
year = {2010}, 
title = {{Alignment-Dependent Ionization of N2, O2, and CO2 in Intense Laser Fields}}, 
author = {Petretti, Simon and Vanne, Yulian V. and Saenz, Alejandro and Castro, Alberto and Decleva, Piero}, 
journal = PRL, 
issn = {0031-9007}, 
doi = {10.1103/physrevlett.104.223001}, 
pmid = {20867163}, 
eprint = {1005.1602}, 
pages = {223001}, 
number = {22}, 
volume = {104}
}

@article{Bucksbaum.PRL.1990, 
year = {1990}, 
title = {{Softening of the H2+ molecular bond in intense laser fields.}}, 
author = {Bucksbaum, PH and Zavriyev, A and Muller, HG and Schumacher, DW}, 
journal = PRL, 
doi = {10.1103/physrevlett.64.1883}, 
pmid = {10041519}, 
url = {http://link.aps.org/doi/10.1103/PhysRevLett.64.1883}, 
pages = {1883--1886}, 
number = {16}, 
volume = {64}, 
month = {04}
}

@article{Posthumus.JPB.2000, 
year = {2000}, 
title = {{Slow protons as a signature of zero-photon dissociation of H2+ in intense laser fields}}, 
author = {Posthumus, J H and Plumridge, J and Frasinski, L J and Codling, K and Divall, E J and Langley, A J and Taday, P F}, 
journal = JPB, 
issn = {0953-4075}, 
doi = {10.1088/0953-4075/33/16/101}, 
pages = {L563}, 
number = {16}, 
volume = {33}, 
}

@article{Tong.PRA.2002, 
year = {2002}, 
title = {{Theory of molecular tunneling ionization}}, 
author = {Tong, X. M. and Zhao, Z. X. and Lin, C. D.}, 
journal = {Phys. Rev. A}, 
issn = {1050-2947}, 
doi = {10.1103/physreva.66.033402}, 
url = {https://link.aps.org/doi/10.1103/PhysRevA.66.033402}, 
pages = {033402}, 
number = {3}, 
volume = {66}
}

@article{Newton.JCP.1969, 
year = {1969}, 
title = {{Metastable Peaks in the Mass Spectra of N2 and NO}}, 
author = {Newton, Amos S and Sciamanna, A F}, 
journal = JCP, 
issn = {0021-9606}, 
doi = {10.1063/1.1670983}, 
pages = {4868--4877}, 
number = {11}, 
volume = {50}
}

@article{Motapon.PSST.2006, 
year = {2006}, 
title = {{Reactive collisions between electrons and NO+ ions: rate coefficient computations and relevance for the air plasma kinetics}}, 
author = {Motapon, O and Fifirig, M and Florescu, A and Tamo, F O Waffeu and Crumeyrolle, O and Varin-Bréant, G and Bultel, A and Vervisch, P and Tennyson, J and Schneider, I F}, 
journal = {Plasma Sources Sci. Technol.}, 
issn = {0963-0252}, 
doi = {10.1088/0963-0252/15/1/004}, 
pages = {23}, 
number = {1}, 
volume = {15}, 
}

@article{Rabadan.JPB.1996, 
year = {1996}, 
title = {{R-matrix calculation of the bound and continuum states of the - system}}, 
author = {Rabadán, I and Tennyson, J}, 
journal = JPB, 
issn = {0953-4075}, 
doi = {10.1088/0953-4075/29/16/018}, 
pages = {3747}, 
number = {16}, 
volume = {29}
}

@article{Feng.OE.2013, 
  year     = {2013}, 
  title    = {Complete analog control of the carrier-envelope-phase of a high-power laser amplifier}, 
  author   = {Feng, C. and Hergott, J.-F. and Paul, P.-M. and Chen, X. and Tcherbakoff, O. and Comte, M. and Gobert, O. and Reduzzi, M. and Calegari, F. and Manzoni, C. and Nisoli, M. and Sansone, G.}, 
  journal  = {Opt. Express}, 
  doi      = {10.1364/oe.21.025248}, 
  pmid     = {24150365}, 
  pages    = {25248}, 
  number   = {21}, 
  volume   = {21}
}

@article{Koke.OL.2008, 
year = {2008}, 
title = {{Fast f-to-2f interferometer for a direct measurement of the carrier-envelope phase drift of ultrashort amplified laser pulses}}, 
author = {Koke, Sebastian and Grebing, Christian and Manschwetus, Bastian and Steinmeyer, Günter}, 
journal = OL, 
issn = {0146-9592}, 
doi = {10.1364/ol.33.002545}, 
pmid = {18978915}, 
pages = {2545}, 
number = {21}, 
volume = {33}
}

@article{Oda_HSakai_2010,
  title = {All-Optical Molecular Orientation},
  author = {Oda, Keita and Hita, Masafumi and Minemoto, Shinichirou and Sakai, Hirofumi},
  journal = {Phys. Rev. Lett.},
  volume = {104},
  issue = {21},
  pages = {213901},
  numpages = {4},
  year = {2010},
  month = {May},
  publisher = {American Physical Society},
  doi = {10.1103/PhysRevLett.104.213901},
  url = {https://link.aps.org/doi/10.1103/PhysRevLett.104.213901}
}

@article{Ohmura_2025,
title = {Attosecond control of molecular tunneling ionization by asymmetric, phase-controlled, two-color laser fields: Molecular control at room temperature},
journal = CPL,
volume = {869},
pages = {142049},
year = {2025},
issn = {0009-2614},
doi = {https://doi.org/10.1016/j.cplett.2025.142049},
url = {https://www.sciencedirect.com/science/article/pii/S0009261425001897},
author = {Hideki Ohmura}
}

@article{Ohmura.PRL.2006, 
year = {2006}, 
title = {{Selective Ionization of Oriented Nonpolar Molecules with Asymmetric Structure by Phase-Controlled Two-Color Laser Fields}}, 
author = {Ohmura, Hideki and Saito, Naoaki and Tachiya, M}, 
journal = PRL, 
issn = {1079-7114}, 
doi = {10.1103/physrevlett.96.173001}, 
url = {http://link.aps.org/doi/10.1103/PhysRevLett.96.173001}, 
pages = {173001}, 
number = {17}, 
volume = {96}, 
month = {05}
}
\bibliographystyle{rsc} 


\end{document}